\documentclass[preprint]{vgtc}               

\graphicspath{{figures/}{pictures/}{images/}{./}} 

\usepackage[T1]{fontenc}                
\usepackage{times}                     

\usepackage{tabu}                      
\usepackage{booktabs}                  
\usepackage{lipsum}                    
\usepackage{mwe}                       
\usepackage{multirow}                   
\usepackage{upgreek}
\usepackage{graphicx}
\usepackage{adjustbox}
\usepackage{makecell}
\usepackage{xspace}
\usepackage{tabularx}
\usepackage{tikz}
\usetikzlibrary{arrows.meta,fit,positioning,backgrounds}
\usepackage{cite}
\AtBeginDocument{%
}

\usepackage{mathptmx}                  
\usepackage{amsmath}

\newcommand{\unitdegree}[1]{{#1}°}
\newcommand{\unitmeter}[1]{{#1}\,m}

\newcommand{\unitmillimeter}[1]{{#1}\,mm}
\newcommand{\unitmicrometer}[1]{{#1}\,$\mu$m}
\newcommand{\unitmillisecond}[1]{{#1}\,ms}
\newcommand{\unitsecond}[1]{{#1}\,sec}

\newcommand{\unithertz}[1]{{#1}\,Hz}

\usepackage[draft]{changes}
\usepackage{xcolor}

\preprinttext{Preprint}
\onlineid{0}
\nocopyrightspace

\AtEndPreamble{%
  \hypersetup{
    pdftitle={Virtual Human Gaze Analysis: A Framework for Real-Time Gaze Mapping and Analysis on Animated Virtual Humans in XR},
    pdfauthor={Christian Merz, Jonathan Tschanter, Carolin Wienrich, Marc Erich Latoschik},
    pdfsubject={Preprint}
  }
}

\vgtccategory{Research}

\vgtcinsertpkg

\title{Virtual Human Gaze Analysis: A Framework for Real-Time \\ Gaze Mapping and Analysis on Animated Virtual Humans in XR}

\author{%
    Christian Merz$^{*\dagger\ddagger}$\\
    \scriptsize christian.merz@uni-wuerzburg.de
\and
    Jonathan Tschanter$^{*\dagger\ddagger}$\\
    \scriptsize jonathan.tschanter@uni-wuerzburg.de
\and
    Carolin Wienrich$^{\ddagger}$\\
    \scriptsize carolin.wienrich@uni-wuerzburg.de
\and
    Marc Erich Latoschik$^{\dagger}$\\
    \scriptsize marc.latoschik@uni-wuerzburg.de
}

\affiliation{%
    \scriptsize
    $^{*}$ These authors have contributed equally to this work.\\
    $^{\dagger}$ Human-Computer Interaction Group, University of Würzburg\\
    $^{\ddagger}$ Psychology of Interactive Systems Group, University of Würzburg
}

\teaser{
\centering
\includegraphics[width=\linewidth]{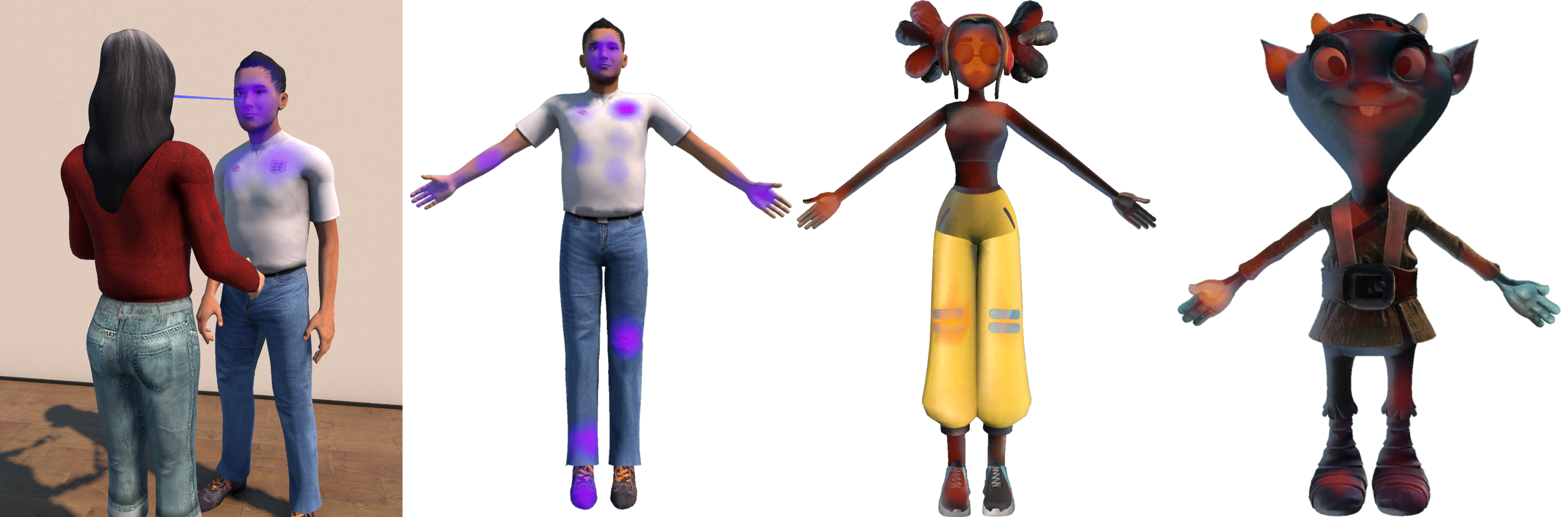}
\caption{
Real-time gaze analysis on animated virtual humans.
On the left, we show visual attention during a social interaction.
On the right, gaze analysis is applied across diverse virtual human styles.
}
\label{fig:teaser}
}

\abstract{
Gaze analysis on virtual humans is important for studying visual attention, body perception, and interaction behavior in Extended Reality (XR). Existing approaches support gaze estimation, surface-based analysis, and virtual human-specific regions of interest, but do not integrate fine-grained localization on deforming virtual human surfaces with semantic mapping and reconstructable analysis. We present Virtual Human Gaze Analysis, a headset-independent framework for gaze analysis on animated virtual humans in XR. The framework maps gaze observations to an animation-stable surface representation that preserves fine-grained locations across virtual human poses while supporting semantic body-region mappings. A modular processing architecture integrates uncertainty-aware accumulation, surface-relative fixation analysis, direct and mirror-mediated viewing, and traceable recording with offline reconstruction and reanalysis. We implement the framework in Unity and develop deterministic evaluation infrastructure for repeatable gaze and animation inputs. We evaluate mapping fidelity and computational cost, robustness to gaze uncertainty, surface-relative fixation analysis, mirror-mediated processing, scalability, and online-to-offline reconstruction. The results characterize the fidelity and runtime trade-offs of the framework and demonstrate deterministic reconstruction of online analyses from recorded gaze and virtual human state. Virtual Human Gaze Analysis provides a reusable framework for fine-grained and traceable gaze analysis on animated virtual humans in XR.

} 

\keywords{Extended reality, eye tracking, gaze analysis, avatars, virtual humans, virtual reality, real-time systems.}

\begin{document}


\firstsection{Introduction}

\maketitle

Extended Reality (XR) is increasingly used for social interaction \cite{Kyrlitsias2022SocialInteractionAgents, Freeman2021BodyAvatarMe}, rehabilitation \cite{Bartl2022EffectsAvatarEnvironment, Hao2022VirtualRealityBasedRehabilitation}, and psychological applications \cite{MatamalaGomez2021VirtualBodyOwnership, Doellinger2024VirtualBodySwapping}.
In many of these settings, virtual humans mediate how users perceive and interact.
Understanding where users look on a virtual human can therefore provide important information about visual attention, body perception, and interaction behavior \cite{LeNaour2017, MiquelNabau2023}.
Reliable gaze analysis on virtual humans is consequently an important methodological capability for XR research.

Existing work provides important foundations for such analyses.
Research on eye tracking in XR has investigated measurement quality, calibration, latency, and gaze-event detection \cite{Clay2019, Adhanom2023, Adhanom2020GazeMetrics, Schuetz2022, Stein2021}.
3D Model-based approaches enable gaze to be associated with objects and locations on three-dimensional surfaces \cite{Stellmach2010, Maurus2014, PfeifferMemili2016, PfeifferRenner2016, Wang2018Objects}, while virtual human-specific studies have analyzed attention to animated characters, anatomical body regions, and virtual-mirror scenarios \cite{LeNaour2017, PorrasGarcia2019, Doellinger2022, MiquelNabau2023, Hartbrich2023}.
Together, these approaches address important parts of gaze analysis in immersive environments.

However, these capabilities are typically addressed separately.
Gaze analysis on animated virtual humans requires gaze observations to remain meaningful as the virtual human deforms, while supporting both fine-grained surface analysis and semantically meaningful body regions.
Different viewing conditions, such as direct and mirror-mediated observation, must also be handled consistently, and sufficient information must be retained to reproduce or revise an analysis after data collection.
Existing approaches address subsets of these requirements, but do not provide an integrated workflow for fine-grained, animation-stable, and reproducible gaze analysis on animated virtual humans.
This raises the question:

\noindent\textbf{RQ: How can gaze observations on animated virtual humans be analyzed in a fine-grained and reproducible manner while remaining suitable for real-time XR applications?}

To address this question, we present \emph{Virtual Human Gaze Analysis}.
We (1) derive analytical, reproducibility, and system requirements, (2) introduce an animation-stable architecture for online and offline analysis, (3) provide an open-source, headset-independent Unity implementation, (4) develop deterministic evaluation and profiling, and(5) demonstrate its use with a physical head mounted display (HMD)--integrated eye tracker in a pilot study.
\section{Related Work}
\label{sec:related-work}

Gaze analysis on animated virtual humans in XR combines gaze estimation, geometric and semantic mapping, temporal alignment, and reproducible recording. We organize prior work around this gaze-to-virtual human analysis pipeline and use \emph{correspondence} specifically for three mappings between representations: from a gaze ray to posed virtual human geometry, from posed geometry to an animation-stable surface, and from that surface to semantic body regions. Gaze estimation, temporal alignment, uncertainty handling, and reconstruction support these mappings but are distinct methodological problems.

\subsection{Eye Tracking and 3D Gaze Estimation in XR}
\label{subsec:related-work-xr}

HMD-integrated eye trackers provide gaze measurements during head and body motion, but a world-referenced gaze additionally depends on head pose, coordinate transformations, timing, and scene state. Surveys describe challenges in calibration, accuracy, precision, data loss, and latency \cite{Clay2019,Adhanom2023,MorenoArjonilla2024,Bozkir2026}, while evaluations show substantial quality variation across HMD eye trackers \cite{Adhanom2020GazeMetrics,Schuetz2022,Stein2021}.

Estimating gaze in a three-dimensional environment also differs from interpreting fixation on a two-dimensional projection. Early work by Pfeiffer et al. contrasted monocular fixation interpretation with binocular estimation of fixation depth and evaluated depth-estimation algorithms for gaze interaction in stereoscopic VR \cite{PfeifferLatoschikWachsmuth2008}. More generally, Wang et al. showed how angular and depth-related gaze errors propagate to reconstructed locations on 3D geometry \cite{Wang2017Accuracy}. Thus, underlying gaze uncertainty must be distinguished from the numerical precision of a subsequent ray--surface intersection.

Raw gaze samples are commonly transformed into fixations or related events, yet detector choice can substantially affect event counts and durations \cite{Salvucci2000,Andersson2017}. Classification is particularly challenging in XR because eye, head, observer, and target motion may occur simultaneously. Proposed approaches include target-similarity, motion-compensated, adaptive-threshold, and three-dimensional methods \cite{Steil2018,Drews2024,Weber2018}. These findings motivate preserving measurement quality and separating gaze acquisition and event interpretation from subsequent surface mapping.

\subsection{Geometric Surface Correspondence}
\label{subsec:related-work-correspondence}

For 3D scenes, object- and surface-relative representations retain spatial information that is lost in viewpoint-dependent 2D gaze plots \cite{Blascheck2017,Sundstedt2022}. Prior systems accumulate gaze directly on vertices or other model-relative surface representations \cite{Stellmach2010,Maurus2014,PfeifferMemili2016}. Wang et al. additionally represented fixations as probability distributions on a surface, emphasizing that gaze localization on geometry is inherently uncertain \cite{Wang2018Objects}. Such analyses depend on the selected geometric representation, including mesh resolution, topology, parameterization, and neighborhood definition.

The first correspondence problem is therefore geometric: determining which object and surface location correspond to a gaze ray. At a broader level, reference resolution in immersive environments similarly concerns associating perceptual evidence with entities in a virtual scene \cite{PfeifferLatoschikWachsmuth2008}. Surface-based virtual human analysis requires this association at a finer scale because attention must be localized not only to a virtual human, but also to a position on its surface.

Animation introduces a second correspondence problem. Model-based approaches can relate gaze to objects in dynamic scenes \cite{PfeifferRenner2016,Ugwitz2022}, but a skinned virtual human continuously changes its posed geometry while retaining an underlying topology. World-space hit positions are therefore unsuitable as persistent identifiers across poses. Fine-grained longitudinal analysis instead requires correspondence between the currently posed surface and an animation-stable surface representation. This geometric correspondence must additionally be temporally aligned with the scene and animation state in which the observation occurred.

\subsection{Semantic Body-Region Correspondence}
\label{subsec:related-work-virtual humans}

Research directly addressing animated characters often represents gaze at a coarser semantic level. Le Naour and Bresciani mapped gaze on animated characters to a skeleton-based representation and linked body-part attention with temporal views \cite{LeNaour2017}. Body-related attention studies similarly aggregate gaze using predefined anatomical regions of interest \cite{PorrasGarcia2019,MiquelNabau2023}. These representations provide interpretable region-level measures but retain less local surface detail than triangle-, vertex-, or texture-based mappings.

This introduces a third correspondence problem: associating fine-grained surface locations with stable semantic or anatomical regions. The geometric and semantic representations serve complementary purposes. Surface correspondence preserves local information, whereas anatomical regions enable hypothesis-driven comparisons between meaningful body areas. A suitable representation should therefore support semantic aggregation without replacing the underlying surface location.

Virtual-mirror studies introduce an additional transformation of the viewing path. Döllinger et al. assigned gaze to moving body regions during mirror exposure \cite{Doellinger2022}, while Hartbrich et al. combined eye tracking with virtual human and embodiment manipulations in a virtual mirror \cite{Hartbrich2023}. Such work motivates a common virtual human-centered representation in which direct and reflected observations can be compared while retaining their viewing provenance. However, existing approaches do not jointly provide fine-grained gaze-to-geometry mapping, animation-stable surface correspondence, and semantic body-region mapping within such a common representation.

\subsection{Reproducible Recording and Reconstruction}
\label{subsec:related-work-reconstruction}

Reproducible XR gaze analysis requires retaining not only derived events but also the measurements, quality information, timing, and scene state from which they were obtained. Ugwitz et al. describe an end-to-end workflow covering acquisition, correction, aggregation, and visualization \cite{Ugwitz2022}, while Sidenmark et al. introduced controlled simulation of accuracy, precision, and data-loss errors for repeatable evaluation \cite{Sidenmark2023}. Visual analytics systems further combine gaze with movement, trajectories, video, and replay to preserve dynamic context \cite{KurzhalsWeiskopf2013,Kurzhals2017,Pathmanathan2023,PathmanathanKurzhals2024,Ren2026}.

For deforming virtual humans, reconstruction also requires sufficient geometric and temporal state to reproduce the original surface mapping after the pose changes. Recording and reconstruction are, therefore, not additional correspondence problems. 
Rather, they preserve the evidence needed to reproduce and revise the correspondence and analysis steps post hoc.

\subsection{Requirements}
\label{subsec:related-work-requirements}

Taken together, prior work leaves three core problems unresolved for gaze analysis on animated virtual humans: (1) mapping a gaze ray to posed virtual-human geometry, (2) relating posed geometry to an animation-stable surface, and (3) associating stable surface locations with semantic or anatomical regions.
These gaps motivate three categories of requirements: analytical (\textbf{REQ-A}), reproducibility and evaluation (\textbf{REQ-E}), and system (\textbf{REQ-S}).

\vspace{0.5em}
\noindent\textbf{Analytical Requirements.}
\vspace{0.25em}

\noindent\textbf{REQ-A1} \emph{Animation-stable surface correspondence.}
Gaze hits must remain comparable across virtual human poses through an animation-stable surface representation
\cite{Wang2017Accuracy,Wang2018Objects,PfeifferRenner2016,LeNaour2017}.

\noindent\textbf{REQ-A2} \emph{Uncertainty-aware analysis.}
Gaze quality and measurement uncertainty must be preserved and considered during surface mapping and accumulation
\cite{Adhanom2020GazeMetrics,Schuetz2022,Sundstedt2022}.

\noindent\textbf{REQ-A3} \emph{Direct and mirror-mediated viewing.}
Direct and reflected gaze must be represented in a common virtual human-centered representation while retaining viewing provenance
\cite{Doellinger2022,Hartbrich2023}.

\noindent\textbf{REQ-A4} \emph{Semantic and anatomical mapping.}
Fine-grained surface locations must support mapping to anatomical regions without replacing the underlying geometric representation
\cite{LeNaour2017,PorrasGarcia2019,MiquelNabau2023}.

\vspace{0.5em}
\noindent\textbf{Reproducibility and Evaluation Requirements.}
\vspace{0.25em}

\noindent\textbf{REQ-E1} \emph{Traceable recording.}
Raw gaze, timing, quality, device, scene, and virtual human information required to interpret derived analyses must be retained
\cite{Stellmach2010,PfeifferRenner2016,Ugwitz2022,Ren2026}.

\noindent\textbf{REQ-E2} \emph{Post-hoc reconstruction.}
Recordings must contain sufficient information to reconstruct surface mappings and rerun analyses after acquisition
\cite{Stellmach2010,PfeifferRenner2016,Ugwitz2022,Ren2026}.

\noindent\textbf{REQ-E3} \emph{Deterministic evaluation.}
Repeatable gaze trajectories and virtual human animations should enable controlled comparisons independent of eye-tracker variability
\cite{Sidenmark2023}.

\vspace{0.5em}
\noindent\textbf{System Requirements.}
\vspace{0.25em}

\noindent\textbf{REQ-S1} \emph{Real-time processing budget.}
Application-side processing cost must be characterized relative to interactive-XR frame budgets, separately from sensor latency where possible
\cite{Stein2021,PfeifferMemili2016}.

\noindent\textbf{REQ-S2} \emph{Device abstraction.}
Device-specific acquisition should be separated from the common analysis pipeline while preserving relevant quality and calibration metadata
\cite{Adhanom2023,Adhanom2020GazeMetrics,MorenoArjonilla2024,Bozkir2026}.

\noindent\textbf{REQ-S3} \emph{Modular processing pipeline.}
Acquisition, event detection, mapping, accumulation, visualization, and recording should be replaceable processing stages
\cite{Andersson2017,Drews2024,Ugwitz2022,PfeifferRenner2016}.

\noindent\textbf{REQ-S4} \emph{Geometry--semantics separation.}
Core processing should remain independent of virtual human-specific semantics, which are introduced as an extensible layer
\cite{Sundstedt2022,PfeifferMemili2016,PathmanathanKurzhals2024}.

\section{Method}
\label{sec:method}

We designed \emph{Virtual Human Gaze Analysis} as a requirement-driven framework for processing gaze on animated virtual humans during interaction and for reconstructing the same analytical representation after data collection.
The method separates device-specific acquisition, scene-dependent path construction, geometric surface correspondence, temporal classification, spatial accumulation, visualization, and persistence through typed stage boundaries.
Its central representation is a source-labeled correspondence to a virtual human's stable mesh topology: a triangle index and barycentric coordinates locate a gaze observation on the currently posed surface while remaining interpretable across animation states.

\begin{figure*}[t]
\centering
\includegraphics[width=\linewidth]{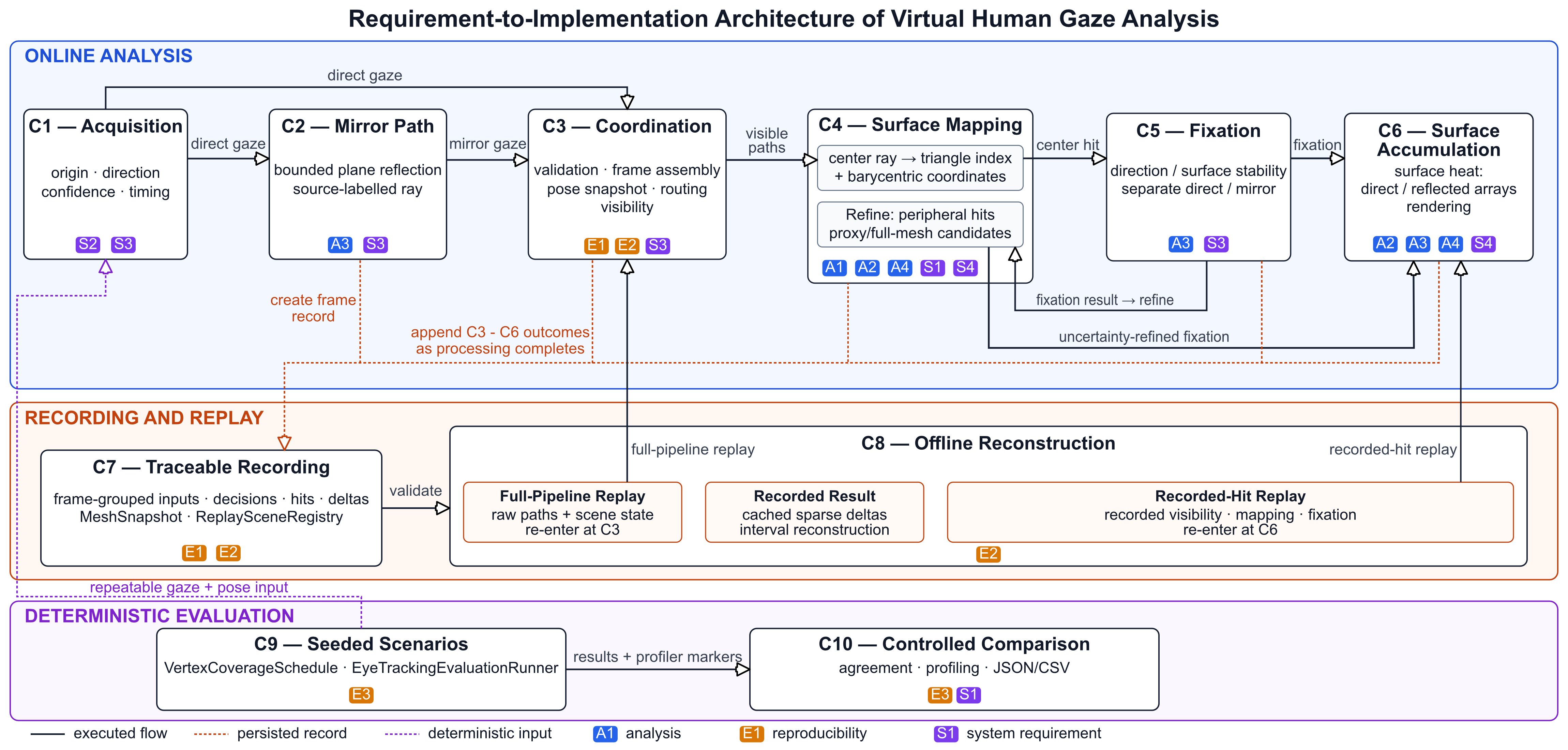}
\caption{
Requirement-to-implementation architecture of Virtual Human Gaze Analysis.
The architecture comprises the online analysis (C1--C6), the recording and offline reconstruction (C7--C8), and the deterministic evaluation (C9--C10).
Arrows denote execution and data flow.
Requirement tags indicate the analytical, reproducibility/evaluation, and system requirements addressed by each component.
}
\label{fig:architecture}
\end{figure*}

The architecture comprises three connected workflows (Figure~\ref{fig:architecture}).
The \emph{online workflow} constructs direct and optional mirror-reflected paths, resolves their visibility, maps them to posed virtual human geometry, classifies fixation state, refines eligible observations with an uncertainty footprint, and accumulates source-specific surface heat.
The \emph{recording and replay workflow} persists raw inputs, settings, derived results, mesh topology, and registered scene state at the level required by the selected offline reconstruction mode.
The \emph{deterministic evaluation workflow} supplies repeatable gaze, target, and animation states and records agreement and timing measurements for controlled pipeline configurations.
Together, these workflows address the analytical (A1--A4), reproducibility (E1--E3), and system (S1--S4) requirements derived in Section~\ref{subsec:related-work-requirements}.

\subsection{Gaze Acquisition, Viewing Paths, and Visibility}
\label{subsec:method-acquisition}

The framework receives per-eye tracking validity, position, gaze direction, confidence, and timing through a device-independent acquisition interface (S2, S3).
Valid eye measurements are combined into a world-space gaze observation from which the framework constructs one or two labeled viewing paths.
The direct path advances from the observer toward the scene.
For mirror-mediated viewing, the original observation is intersected with a mirror plane and reflected before analysis.
Both paths retain the confidence and timing of the originating measurement while carrying distinct ray geometry and a direct or mirror-reflected source label (A3).

Before virtual human-surface mapping, each path is resolved against registered scene entities.
The visibility result indicates whether the intended virtual human is reached and, when occluded or rejected, retains the corresponding occluder identifier or rejection outcome.
Visibility, therefore, forms an explicit, recordable stage rather than an implicit consequence of the virtual human-mesh intersection.
This stage provides the same scene interpretation to online analysis and offline replay (E1, E2, S3).

\subsection{Animation-Stable Surface Correspondence}
\label{subsec:method-surface-mapping}

For each queried frame, the currently posed vertices of the skinned virtual human are captured, while the triangle topology, vertex indices, and UV coordinates remain those of the shared mesh.
A two-sided ray--triangle intersection yields a triangle index and barycentric coordinates together with local and world hit positions, the surface normal, distance, confidence, uncertainty, source, and optional anatomical metadata.
The triangle and barycentric pair identify the same topological surface location as the virtual human deforms and can be evaluated against the recorded or current pose (A1).
This animation-stable correspondence is the common input to fixation analysis, surface accumulation, semantic annotation, recording, and offline reconstruction.

Anatomical information is added as a semantic layer on top of the geometric correspondence.
Triangle-consistent region masks derived from humanoid-bone influences associate a hit and affected vertices with a region identifier and name while preserving the underlying triangle and barycentric location (A4, S4).
Consequently, the same observation supports fine-grained surface analysis, region-level aggregation, and visualization.

\subsection{Temporal Classification and Spatial Uncertainty}
\label{subsec:method-uncertainty}

The method treats tracking confidence, configured angular measurement uncertainty, and the numerical result of ray--surface intersection as distinct quantities.
Confidence participates in sample validation and remains attached to recorded observations.
The uncertainty angle $\theta_u$ is supplied as a device- and configuration-specific measurement characteristic and determines the spatial footprint used for accumulation (A2).

Temporal classification operates on the center-ray mapping prior to the uncertainty footprint being generated.
For each viewing source, the classifier maintains an independent temporal state and evaluates direction stability and stability relative to an anchored virtual human-surface location.
Direction stability is evaluated over the minimum-fixation-duration window: angular velocity is the angular change between consecutive normalized gaze directions divided by their sample interval, and angular dispersion is the maximum deviation from the window's normalized mean direction.
The direction criterion is satisfied only while both measures remain below their configured thresholds.

Surface-relative stability stores a triangle--barycentric anchor and reconstructs it on the current pose.
Displacement from this anchor to the current hit is measured by a bounded shortest-path search over the posed mesh adjacency graph using posed edge lengths, then converted to an angular displacement relative to the eye-to-surface distance.
The surface criterion is satisfied when this displacement remains below the configured surface-angle threshold.
Brief missing-hit intervals can be tolerated, while anatomical-region changes must persist before starting a new target segment.
Overall stability is satisfied when either the direction or surface criterion holds. 
A fixation begins once this state has persisted for the configured minimum duration.
Direction-stable fixations are classified as \textit{static}, while \textit{surface pursuit} is assigned only when surface stability holds without direction stability.

After fixation classification, samples eligible for accumulation are refined with peripheral rays distributed around the center direction according to $\theta_u$.
Their intersections retain angular offsets and falloff weights.
The resulting footprint represents spatial ambiguity as multiple weighted surface contributions rather than treating the center intersection as an equally precise measurement (A2, S3).
Because refinement follows temporal classification, fixation decisions remain independent of peripheral rays.
For sample-level mapping, the center hit takes precedence. 
If it misses, the peripheral hit minimizing distance plus $(\alpha/\theta_u)^2$ times the angular weight is selected, while all weighted hits remain available for surface accumulation.

\subsection{Surface Accumulation and Visualization}
\label{subsec:method-representation}

For an eye-to-surface distance $d$, the angular uncertainty defines a world-space footprint radius
\begin{equation}
r_w = d\tan\theta_u.
\label{eq:surface-footprint}
\end{equation}
The surface accumulator distributes each center or peripheral contribution over the posed mesh with a distance-weighted geodesic kernel.
Barycentric coordinates seed the vertices of the intersected triangle, and the adjacency graph propagates surface heat within the footprint.
Optional vertex-area weighting and anatomical-region restriction provide explicit accumulation policies.

Direct and mirror-reflected observations update separate surface-heat arrays and can subsequently be inspected separately or combined (A2, A3).
When both paths are active, their contributions are normalized within a shared per-frame heat budget.
The analytical surface-heat arrays remain independent of their visualization: vertex colors and gradients provide an interactive heatmap, whereas recording and offline reconstruction operate on typed surface hits and sparse heat deltas (A4, S3, S4).

\subsection{Traceable Recording and Tiered Reconstruction}
\label{subsec:method-recording}

The recording workflow preserves frame-grouped evidence for traceability and reconstruction, including gaze paths, settings, stage outcomes, mesh and semantic data, sparse heat deltas, and registered scene state (E1).
Invalid and rejected observations remain explicit records linked to their inputs and decision outcomes.

Offline reconstruction provides three progressively earlier re-entry points into the pipeline (E2): \emph{recorded-result reconstruction} sums sparse heat deltas without rerunning analysis. 
\emph{Recorded-hit replay} reuses recorded visibility, mapping, and fixation results and reruns surface accumulation.
\emph{Full-pipeline replay} restores registered scene state and reruns the analysis engine from recorded viewing paths.
Mode-specific compatibility validation establishes that the recording contains the geometry, configuration, scene state, and stage evidence required by the selected mode.

A record-for-offline-analysis runtime mode captures reconstruction-complete inputs and scene state while omitting online mapping, fixation classification, surface accumulation, and heatmap rendering.
It therefore supports experiments that prioritize acquisition-time processing headroom and perform their surface analysis after the XR session (E1, E2, S1).

\subsection{Deterministic Evaluation}
\label{subsec:method-deterministic-evaluation}

The evaluation workflow supplies seeded target schedules, ideal valid gaze paths, and deterministic animation sampling (E3).
Within each repetition, configurations receive the same targets and phases, enabling repeatable agreement and profiling comparisons for mapping, uncertainty, fixation, offline reconstruction, scalability, and computational cost (E3, S1).

\section{Implementation}
\label{sec:implementation}

We implemented \emph{Virtual Human Gaze Analysis} as a modular Unity package\footnote{The package will be released as open source following peer review.} requiring Unity~6000.0 or later.
The reference implementation uses RealityStack IO~2.3.7 \cite{Kern2023RealityStackIO} for device-independent gaze acquisition.
A Unity-facing \texttt{SkinnedMeshGazeAnalysisCoordinator} integrates scene and frame state, while \texttt{GazeAnalysisEngine} executes the typed processing stages.
The same engine and stage interfaces are used for online analysis and offline replay, allowing recorded evidence to re-enter the pipeline at defined component boundaries (Figure~\ref{fig:architecture}).

\subsection{Online Analysis (C1--C6)}
\label{subsec:implementation-online}

\paragraph{C1: Device-Independent Acquisition.}
C1 converts provider-specific per-eye measurements into the device-independent world-space gaze observation consumed by the pipeline.
\texttt{RealityStackEyeTrackingInput} accesses the active provider through RealityStack IO's \texttt{IEyeTracking} interface and retains validity, position, direction, and confidence for each eye.
With two valid eyes, origins and confidence values are averaged, and the gaze direction is obtained from the normalized sum of the two directions. With one valid eye, that eye's measurement is used directly.
A configurable forward offset moves the direct-ray origin away from near-observer geometry, such as the head of a self-virtual human.

\paragraph{C2: Mirror Path.}
C2 derives the direct and optional mirror-reflected viewing paths from the observation produced by C1.
The direct path uses the start-offset gaze ray, whereas the mirror provider intersects the original ray with a bounded mirror plane, reflects the direction, and advances the reflected origin slightly to avoid re-intersection with the plane.
Both paths retain the timing and confidence of the same eye-tracking observation while carrying distinct geometry and source labels.

\paragraph{C3: Online Coordination.}
C3 assembles validated observations into a coherent analysis frame and coordinates the downstream stages.
The coordinator validates frame timing, target geometry, ray direction, and confidence before submitting a typed frame to the engine.
Within a frame, the engine reuses one validated posed-mesh snapshot, maintains source-partitioned fixation state for direct and reflected paths, applies frame-level surface-heat, and publishes visualization only after both paths have completed.
Before C4, visibility is resolved against registered scene entities. 
Processing continues only when the intended virtual human is reached, while the identity of an occluder or a specific rejection outcome is retained for recording and recorded-hit replay.

\paragraph{C4: Surface Mapping.}
C4 realizes the animation-stable correspondence of Section~\ref{subsec:method-surface-mapping} on Unity \texttt{SkinnedMeshRenderer} geometry.
\texttt{SkinnedMeshGazeSurfaceMapper} caches the posed vertices used within a frame and performs two-sided ray--triangle intersection while retaining the shared mesh topology, vertex indices, and UV coordinates.
Each valid mapping is represented by its triangle--barycentric correspondence together with the associated geometric and provenance metadata.

\emph{Proxy broad phase.}
An optional reduced proxy mesh limits the tested full-resolution triangles without changing the final representation.
Proxy intersections identify candidate regions of the original mesh. 
Only the associated full-resolution triangles are then tested for the final hit, with optional adjacency expansion and full-mesh fallback.
Diagnostics can audit proxy misses and disagreements against full-mesh mapping, while candidate tests for uncertainty rays can be batched using Unity Jobs and Burst compilation.

\emph{Anatomical assignment.}
Anatomical masks are derived from the virtual human's humanoid-bone and skinning information and applied as a semantic layer over the geometric correspondence.
Assignments are triangle-consistent, and overlapping regions use a deterministic specificity order so that more specific distal regions take precedence over broader regions.
Region identifiers augment, but do not replace, the triangle and barycentric surface location.

\paragraph{C5: Fixation Classification.}
C5 applies the direction- and surface-relative criteria defined in Section~\ref{subsec:method-uncertainty} to the center hit produced by C4.
The engine maintains independent \texttt{GazeFixationAnalysisStage} state for each viewing source, including temporal direction windows and surface anchors.
The stage emits the current fixation state and distinguishes static fixation from surface pursuit while retaining brief-gap and target-transition state across frames.

\paragraph{C6: Surface Accumulation.}
C6 refines fixation-eligible center hits with the configured uncertainty samples and converts the resulting weighted surface evidence into vertex-indexed surface heat.
By default, three peripheral rays are placed on a ring of radius $0.75\theta_u$ and the ring orientation advances by $60^{\circ}$ per sample. 
These rays affect spatial accumulation but not C5's fixation decision.
\texttt{SurfaceHeatAccumulator} stores direct and reflected surface heat in separate arrays and propagates each contribution over posed mesh adjacency using the geodesic accumulation defined in Section~\ref{subsec:method-representation}.
The reference implementation lower-bounds the world-space footprint radius at 0.005 Unity units before converting it to mesh-local scale using the renderer's largest absolute scale component.
A separate visualization step maps the analytical surface-heat arrays to vertex colors while visualization settings do not modify the stored analytical values.

\subsection{Recording and Replay (C7--C8)}
\label{subsec:implementation-recording-replay}

\paragraph{C7: Traceable Recording.}
C7 records the evidence required to interpret an online result or reconstruct it offline.
Persistence is exposed through \texttt{IGazeAnalysisRecorder} and the reference recorder implements this interface through \texttt{GazeAnalysisRecordingAdapter}.
The versioned, frame-grouped payload retains gaze and path inputs, configuration and stage outcomes, sparse surface-heat deltas, mesh and semantic state, and replay-relevant scene state. 
Invalid and rejected observations remain explicit records rather than being omitted.
At trial start, the scene registry assigns stable identifiers and roles to relevant scene entities---including the target virtual human, other virtual humans, mirrors, and rigid occluders---and records geometry fingerprints and reconstruction definitions, while subsequent frames retain changed state needed for replay.
During full online processing, derived results and sparse heat deltas are stored alongside reconstruction inputs. 
The record-for-offline-analysis mode instead preserves reconstruction-complete inputs and scene state while bypassing online mapping, fixation classification, surface accumulation, visualization, and proxy auditing.

\paragraph{C8: Offline Reconstruction.}
C8 reconstructs analytical state from C7 recordings at three pipeline re-entry points.
\emph{Recorded-result reconstruction} directly sums stored sparse surface-heat deltas over the selected interval.
\emph{Recorded-hit replay} reuses recorded visibility, mapping, and fixation results and reruns surface accumulation.
\emph{Full-pipeline replay} restores the recorded scene state frame by frame and reruns visibility, center mapping, source-specific fixation, uncertainty refinement, and accumulation from the recorded viewing paths.
A compatibility validator checks the evidence required by the selected mode, including recording version, geometry and configuration fingerprints, poses, stage outcomes, and replay-relevant scene state.
All modes produce direct, reflected, and combined surface-heat arrays in the same stable vertex representation used online. 
These can be inspected on the virtual human or exported as a 2D heatmap using recorded UV coordinates.

\subsection{Deterministic Evaluation (C9--C10)}
\label{subsec:implementation-deterministic-evaluation}

\paragraph{C9: Seeded Scenarios.}
C9 provides repeatable gaze, target, and animation inputs for controlled evaluation.
\texttt{EyeTrackingEvaluationRunner} evaluates configurations against the same seeded vertex schedule and acquisition/fixation phases, with optional direct or mirror-reflected viewing paths.
For each target, it samples the animated virtual human surface, directs ideal valid gaze toward the scheduled vertex, and records the target, phase, viewing path, and repetition identifiers.

\paragraph{C10: Controlled Comparison.}
C10 executes configurations independently and optionally compares full-processing configurations against a common reference with the same seeded schedule.
The runner records agreement diagnostics and measures runtime cost through Unity \texttt{ProfilerRecorder} connected to stage-specific \texttt{ProfilerMarker}s for acquisition, surface mapping, fixation, surface accumulation, and recording.
Recordings preserve configuration, workload, outcome, and timing information. 

\section{Evaluation}
\label{sec:evaluation}

We evaluated the framework with respect to mapping fidelity, robustness, computational performance, scalability, and reproducibility.
The deterministic evaluation addresses the following six questions:
(1) whether proxy-assisted mapping preserves the surface-intersection results of the Full Mesh reference while reducing processing cost,
(2) how gaze-to-surface mapping and uncertainty-aware accumulation behave under controlled gaze uncertainty,
(3) whether the surface-relative fixation classifier maintains fixation for gaze anchored to a moving virtual human surface,
(4) what additional processing cost is introduced by processing mirror-reflected gaze,
(5) how processing cost scales with the number of simultaneously analyzed virtual humans,
and (6) whether offline reconstruction reproduces the corresponding online result.
These evaluations use simulated gaze and deterministic virtual human states to isolate the computational properties of the analysis pipeline from variability introduced by physical eye tracking.
They therefore evaluate the framework's computational behavior rather than end-to-end eye-tracking accuracy or human gaze behavior.
We additionally report a participant-based feasibility pilot to demonstrate operation of the framework with physical gaze input from an HMD-integrated eye tracker.
For all evaluations, we used a standalone build using Unity 6000.3.11f1 on a PC equipped with an 11th Gen Intel Core i9-11900, an NVIDIA GeForce RTX 3080, and 64\,GB RAM running Windows 11.

\subsection{Deterministic Evaluation}

Each deterministic evaluation was repeated five times using different random seeds.
For each repetition, target vertices were sampled from predefined anatomical regions, resulting in a different set of evaluated surface locations.
Configurations compared within a repetition used the same target schedule, gaze samples, and animation states.
This design enabled reproducible sample-wise comparisons within each repetition while varying the evaluated surface locations across repetitions.
Gaze samples were generated at \unithertz{90}.

Burst compilation version 1.8.28 was enabled, and VSync was disabled.
The evaluated virtual human was a VALID virtual human \cite{do2023} consisting of 32,875 vertices and 58,724 triangles.
Unless stated otherwise, the virtual human performed an idle animation.
Fixation classification used a minimum duration of \unitsecond{0.12}, a maximum gaze angular velocity of \unitdegree{20} per second, and a maximum angular dispersion of \unitdegree{2}.
Surface-target stability required a maximum surface-relative angular dispersion of \unitdegree{2}.
Body-region transitions required \unitsecond{0.08} persistence, and missing mesh intersections were tolerated for up to \unitsecond{0.05}.
Target-anchor reacquisition used the same \unitsecond{0.05} grace interval.
Deterministic evaluation made all simulated samples eligible for analysis.

Processing cost was measured in milliseconds using the framework's profiling instrumentation.
For each repetition, we first computed the corresponding timing and agreement statistics over that repetition's samples and then summarized these run-level values across the five repetitions.
Agreement measures are interpreted only for configurations evaluated within the same repetition and seeded reference schedule, while timing comparisons across separately generated reports are treated as contextual.
We report timing and agreement measures across the five repetitions together with experiment-specific metrics described in the respective subsections.
Unless stated otherwise, values are reported as mean (SD) across the five repetitions.
Percentages are computed within each repetition and subsequently averaged across repetitions.
Tail latency is reported as the mean (SD) of the run-level 95th percentiles (p95).

\subsubsection{Mapping Fidelity and Processing Cost}

We compared Full Mesh, Proxy, and Recording in a single-virtual-human, direct-viewing condition.
For each repetition, we sampled 20 target vertices from each of the 17 anatomical regions, yielding 340 targets.
Full Mesh was the computational reference for evaluating Proxy agreement.
Proxy used a mesh-reduction factor of 20, at most six proxy candidates, one adjacency expansion step, and a broad-phase distance threshold of 0.05 without full-mesh fallback.
Recording bypassed online surface mapping and was therefore included only in the processing-cost comparison.

Proxy reduced mean processing cost by 21.1\% relative to Full Mesh, with reductions ranging from 18.9\% to 24.0\%.
The mean p95 decreased by 9.4\%, while Recording reduced the mean processing time by 84.8\%.
Stage-level profiling showed that most of the reduction for Proxy occurred in surface mapping, for which the mean processing cost decreased from \unitmillisecond{0.871} to \unitmillisecond{0.324}.

Proxy reproduced the Full Mesh hit/no-hit outcome for 94.85\% of paired samples and produced no false-positive intersections.
Among samples for which both methods produced an intersection, triangle agreement was 94.39\% and anatomical-region agreement was 99.35\%.
Although 94.63\% of these shared intersections differed by at most \unitmicrometer{1}, the error distribution contained a small number of substantially larger disagreements: the median hit-point error was 0, whereas the mean was \unitmillimeter{5.35} and p95 \unitmillimeter{12.70}.

False negatives were concentrated in the upper limbs.
The highest rates occurred for the left hand (24.38\%), right hand (17.75\%), and left lower arm (13.59\%).
Upper-limb regions accounted for 79.1\% of all false negatives and 53 of the 69 complete target failures.
Proxy candidates were generated for every sample.
Thus, these false negatives occurred when the generated candidate set did not include the full-resolution intersection identified by Full Mesh.

\subsubsection{Controlled Gaze Perturbation}

We evaluated the method under a controlled angular perturbation of \unitdegree{$1.6$} applied to each generated gaze direction, using the reported average Meta Quest Pro accuracy as reference~\cite{Wei2023PreliminaryStudyEye}. 
When uncertainty rays were enabled, the uncertainty-cone half-angle was set to the same value ($\theta_u = \unitdegree{1.6}$).
After the acquisition interval, each target was observed for a \unitsecond{0.5} stable dwell.
We compared Full Mesh using only the center ray with Full Mesh using three uncertainty rays (UR) on a ring of radius $0.75\theta_u$.

Uncertainty rays increased correct-region selection from 48.18\% to 67.00\% and reduced samples without a virtual human intersection from 31.89\% to 5.69\% (Table~\ref{tab:uncertainty_mapping}).
At least one ray intersected the target anatomical region for 85.81\% of samples.
However, wrong-region selection also increased from 19.93\% to 27.30\%.
Correct and incorrect regions occurred simultaneously among the sampled intersections for 43.30\% of samples, indicating that the uncertainty footprint can span multiple regions despite retaining one selected mapping per sample.
Uncertainty sampling also increased computational cost.
Mean processing cost was \unitmillisecond{3.102} (\unitmillisecond{0.222}) for Full Mesh and \unitmillisecond{6.049} (\unitmillisecond{0.372}) with uncertainty rays.
The corresponding mean p95 values were \unitmillisecond{4.384} (\unitmillisecond{0.281}) and \unitmillisecond{8.515} (\unitmillisecond{0.546}), respectively.

\begin{table}[h]
\centering
\caption{
Mapping outcomes under a \unitdegree{1.6} gaze-direction perturbation with and without uncertainty rays (UR).
Correct, Wrong, and None refer to the single selected mapping
(center hit if available, otherwise the highest-ranked peripheral hit).
Any-ray correct indicates that at least one sampled ray intersected the
target region.
}
\label{tab:uncertainty_mapping}
\begin{tabular}{lrrrr}
\hline
Condition & Correct & Wrong & None & Any-ray correct \\
\hline
Full Mesh      & 48.18\% & 19.93\% & 31.89\% & 48.18\% \\
\ \ + UR       & 67.00\% & 27.30\% &  5.69\% & 85.81\% \\
\hline
\end{tabular}
\end{table}

\subsubsection{Surface Pursuit}

We evaluated whether the surface-relative fixation classifier maintained fixation while simulated gaze remained anchored to a moving virtual-human surface target.
The virtual human followed a sinusoidal lateral motion with an amplitude of \unitmeter{0.5} and a frequency of \unithertz{1}.
After a \unitsecond{0.25} acquisition interval, each target was observed for a \unitsecond{2} dwell using Full Mesh mapping.

During the evaluated dwell, 96.49\% of samples maintained an active fixation.
Of these, 87.39\% were classified as surface pursuit and 9.11\% as static fixation (Table~\ref{tab:surface_pursuit}).
At the target level, 81.65\% of targets maintained fixation throughout the complete dwell, with a median target-level fixation rate of 100\%.

\begin{table}[h]
\centering
\caption{Surface-pursuit outcomes across the five repetitions.}
\label{tab:surface_pursuit}
\begin{tabular}{lr}
\hline
Measure & Result \\
\hline
Samples with active fixation & 96.49\% \\
Samples classified as surface pursuit & 87.39\% \\
Samples classified as static fixation & 9.11\% \\
Targets maintaining fixation throughout dwell & 81.65\% \\
Median target-level fixation rate & 100\% \\
\hline
\end{tabular}
\end{table}

\subsubsection{Processing Cost with Mirror-Reflected Viewing}

We evaluated whole-sample processing cost for matched direct-target and mirror-target conditions with direct and mirror-reflected processing enabled.
For direct-target samples, the direct path reached the virtual human, while mirror availability was checked but no reflected path was produced.
For mirror-target samples, the direct path was evaluated but did not reach the virtual human, after which the reflected path was generated and processed.
The reported timing therefore covers the complete processing of one input sample under the respective target condition rather than an isolated direct or reflected branch.
In the setup, the head target was intentionally excluded from direct viewing because it is not meaningfully observable from the first-person perspective, while it remained available through the mirror.
For a like-for-like comparison, we therefore considered only target identities available through both viewing routes.
Across these matched targets, mirror-target samples required \unitmillisecond{1.820} more mean processing time for Full Mesh and \unitmillisecond{1.023} more for Proxy than direct-target samples, whereas Recording differed by only \unitmillisecond{0.005} (Table~\ref{tab:mirror}).
Surface-mapping cost did not increase for mirror-target samples.
Heatmap-update and recording cost increased by \unitmillisecond{0.154} for Full Mesh and \unitmillisecond{0.170} for Proxy, while fixation processing increased by \unitmillisecond{0.012} and \unitmillisecond{0.013}, respectively.
These profiled stages accounted for only part of the overall timing difference.

\begin{table}[h]
\centering
\caption{Whole-sample processing cost for matched direct-target and reflected-target conditions with direct and mirror-reflected processing enabled. Timing covers the complete processing of each input sample rather than an isolated viewing-path branch, The direct target and reflected target columns therefore represent separate target conditions and must not be added. Values are mean (SD) across five runs.}
\label{tab:mirror}
\begin{tabular}{lrr}
\hline
Configuration & Direct target [ms] & Reflected target [ms] \\
\hline
Full Mesh & 2.369 (0.006) & 4.189 (0.010) \\
Proxy     & 1.978 (0.022) & 3.001 (0.010) \\
Recording & 0.460 (0.003) & 0.465 (0.002) \\
\hline
\end{tabular}
\end{table}

\subsubsection{Scaling with Virtual Human Count}

We evaluated processing cost with 1, 2, 3, 5, and 8 simultaneously present virtual humans.
Mean processing time increased from \unitmillisecond{3.732} (\unitmillisecond{0.093}) to \unitmillisecond{6.083} (\unitmillisecond{0.188}) for Full Mesh and from \unitmillisecond{3.100} (\unitmillisecond{0.173}) to \unitmillisecond{5.095} (\unitmillisecond{0.142}) for Proxy between one and eight virtual humans (Table~\ref{tab:virtual human-scaling}).
Over the same range, Recording increased from \unitmillisecond{0.438} (\unitmillisecond{0.006}) to \unitmillisecond{1.186} (\unitmillisecond{0.040}).

Depending on virtual-human count, Proxy reduced mean processing time by 13.9\% (5.2\%) to 19.4\% (3.2\%) relative to Full Mesh.
These were the minimum and maximum mean reductions observed with five and three virtual humans, respectively.

At eight virtual humans, the mean run-level p95 processing time was \unitmillisecond{9.686} (\unitmillisecond{0.380}) for Full Mesh and \unitmillisecond{8.840} (\unitmillisecond{0.262}) for Proxy.
In the eight-virtual-human Full Mesh condition, an average of 2.731 (0.002) virtual humans per sample underwent detailed surface evaluation.
All reported variability values represent standard deviations across the five runs.

\begin{table}[h]
\centering
\caption{Processing time across virtual-human counts (\#), reported as mean (standard deviation) across five runs.}
\label{tab:virtual human-scaling}
\begin{tabular}{rrrr}
\toprule
\# & Full Mesh [ms] & Proxy [ms] & Recording [ms] \\
\midrule
1 & 3.732 (0.093) & 3.100 (0.173) & 0.438 (0.006) \\
2 & 3.778 (0.064) & 3.092 (0.095) & 0.457 (0.013) \\
3 & 4.245 (0.657) & 3.406 (0.412) & 0.564 (0.131) \\
5 & 5.077 (0.528) & 4.378 (0.587) & 0.896 (0.158) \\
8 & 6.083 (0.188) & 5.095 (0.142) & 1.186 (0.040) \\
\bottomrule
\end{tabular}
\end{table}

\subsubsection{Online vs. Offline Reconstruction}

We evaluated whether online gaze analyses could be reproduced offline from the recorded gaze inputs and virtual-human state.
During offline full-pipeline replay, surface mapping, fixation classification, and surface accumulation were rerun and compared with the corresponding online results.
Across all evaluated repetitions, we observed no disagreements in surface mappings or fixation classifications and no differences in surface-heat values according to the evaluation comparison criteria.
Triangle indices, fixation labels, and surface-heat arrays matched exactly.
This demonstrates deterministic online-to-offline reconstruction for the evaluated configurations and scene states.

\begin{table*}[ht]
\centering
\caption{
Target intersection time and target dwell on the instructed anatomical region in the pilot study, together with the static and surface-pursuit components of target dwell and the most-attended non-target anatomical region.
Values are mean (standard deviation) in seconds across participant-level means, collapsed across virtual humans.
Target intersection time includes all center-ray samples mapped to the instructed region, while target dwell includes only center-ray samples classified as fixation and is the sum of static and surface-pursuit.
The non-target region is the region with the highest mean non-target fixation within each target--movement condition.
The virtual human was visible for \unitsecond{5}.
}
\label{tab:pilot_target_hit_dwell}
\begin{tabular}{llcccclc}
\toprule
Target & Movement & Target intersection & Target & Static & Surface-pursuit & Most-attended & Non-target \\
Region & & time [s] & dwell [s] & fixation [s] & fixation [s] & non-target region & fixation [s] \\
\midrule
Head & A-pose & 4.49 (0.31) & 3.38 (0.14) & 2.95 (0.15) & 0.43 (0.12) & Upper body left & 0.08 (0.11) \\
& Animation & 4.72 (0.13) & 3.57 (0.31) & 3.17 (0.36) & 0.40 (0.06) & Upper body left & 0.06 (0.05) \\
Upper body & A-pose & 4.79 (0.17) & 4.44 (0.19) & 3.41 (0.47) & 1.03 (0.43) & Head & 0.10 (0.16) \\
& Animation & 3.96 (0.59) & 2.74 (0.43) & 1.64 (0.26) & 1.10 (0.18) & Head & 0.15 (0.10) \\
Left hand & A-pose & 3.58 (0.98) & 3.18 (1.05) & 2.70 (0.93) & 0.48 (0.28) & Abdomen & 0.03 (0.04) \\
& Animation & 2.16 (0.30) & 1.39 (0.07) & 1.00 (0.12) & 0.39 (0.08) & Head & 0.39 (0.31) \\
Right hand & A-pose & 3.88 (1.15) & 3.58 (1.11) & 3.01 (0.92) & 0.57 (0.36) & Abdomen & 0.06 (0.07) \\
& Animation & 1.85 (0.41) & 1.13 (0.16) & 0.78 (0.12) & 0.34 (0.10) & Head & 0.36 (0.17) \\
Left foot & A-pose & 3.42 (1.05) & 3.13 (1.07) & 2.38 (0.86) & 0.75 (0.37) & Right foot & 0.21 (0.26) \\
& Animation & 1.93 (0.24) & 0.91 (0.22) & 0.54 (0.12) & 0.38 (0.14) & Right foot & 0.16 (0.26) \\
Right foot & A-pose & 3.59 (0.78) & 3.07 (0.74) & 2.40 (0.77) & 0.67 (0.27) & Left foot & 0.17 (0.20) \\
& Animation & 2.29 (0.22) & 1.08 (0.25) & 0.64 (0.10) & 0.44 (0.19) & Left foot & 0.12 (0.15) \\
\bottomrule
\end{tabular}
\end{table*}

\subsection{Pilot Study}
\label{subsec:pilot-evaluation}

We complement the deterministic evaluations with a pilot study demonstrating the framework pipeline's operation using physical eye-tracking input.
The pilot study had five participants with a mean age of 28 (SD = 1.79), 3 female and 2 male, and 1 participant who corrected their vision with contact lenses.
The study was conducted in accordance with the Declaration of Helsinki. 
Under the applicable regulations and policies of our institution, this study did not require ethics review. 
All participants provided informed consent before participation.
We conducted the pilot study in VR using a Meta Quest Pro connected to a desktop computer with Meta Horizon Link.
Before data collection, participants completed the Meta Quest Pro's standard eye-tracking calibration procedure.

At the start of each trial, no virtual human was visible. 
Participants were instructed to look at one of six target regions: the head, upper body, left or right hand, and left or right foot. 
The virtual human then appeared \unitmeter{2} in front of the participant for \unitsecond{5}.
We used two different virtual humans (see \autoref{fig:teaser}), one from Mixamo \cite{mixamo} and one from the VALID dataset \cite{do2023}.
Each virtual human was presented either in a static A-pose or animated.
Each participant completed two repetitions of every combination of virtual human (2), motion condition (static, animated), and instructed target (6) with counterbalanced condition order.

\begin{figure}[t]
    \centering
    \includegraphics[width=0.7\linewidth]{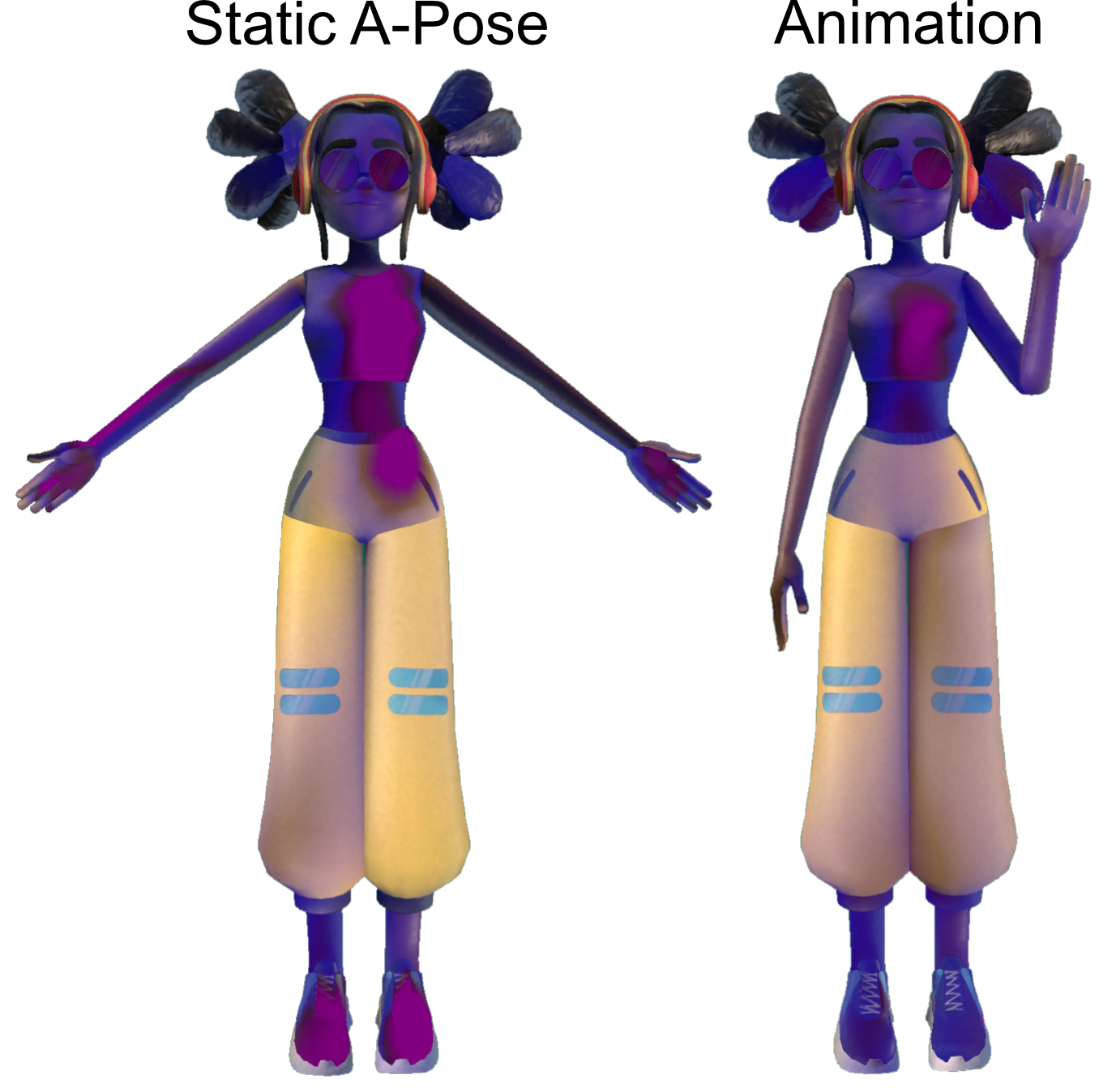}
    \caption{Surface-accumulation visualizations across all participants for the A-pose condition and the Animation condition of one avatar.}
    \label{fig:pilot_surface_accumulation}
\end{figure}

Pilot recordings were processed using the full analysis pipeline with Full Mesh mapping, fixation classification, and uncertainty-ray refinement for surface accumulation.
Both temporal metrics were calculated exclusively from the center-ray anatomical assignment: uncertainty rays contributed to surface-heat accumulation but did not affect target intersection time, target dwell, or fixation classification.
Target intersection time was computed as the accumulated time during which the center ray mapped to the instructed anatomical region, irrespective of fixation classification.
Target dwell was computed as the accumulated time of center-ray fixations mapped to the instructed anatomical region and is therefore the sum of static and surface-pursuit fixation on the target.
Because the instructed anatomical region was known and each virtual human was visible for \unitsecond{5}, target intersection time describes how much of the instructed viewing interval was mapped to the intended body region, whereas target dwell describes the fixation-classified subset of this time.
The upper-body target comprised the abdomen and the central, left, and right upper-body regions.
For each participant, target intersection and dwell values were first averaged across repetitions.
We then report the mean and standard deviation across participants.
We observed no systematic descriptive differences in target intersection time or target dwell between the two virtual-human models and therefore collapsed the reported values across models.
Both target intersection time and target dwell were descriptively lower during animation for the upper-body and limb targets, but not for the head target (see~\autoref{tab:pilot_target_hit_dwell}).
\autoref{fig:pilot_surface_accumulation} shows the surface-accumulation averaged across participants.

\section{Discussion}

The evaluation assesses the feasibility of the approach and highlights trade-offs among mapping fidelity, gaze uncertainty, temporal interpretation, reproducibility, and processing cost. 
While the deterministic evaluations isolate these properties, the pilot demonstrates end-to-end feasibility with physical eye-tracking. 
Real-time suitability, therefore, depends on the hardware, the selected analysis configuration, the scene workload, and the XR application budget.

\subsection{Deterministic Evaluation}

\paragraph{Mapping Fidelity and Processing Cost.}
Among shared intersections, Proxy preserved anatomical-region labels more often than exact triangle identity. However, Proxy also introduced false negatives, particularly in distal upper-limb regions.
Its omissions were concentrated on the hands and lower arms, however, and may therefore systematically underrepresent attention to small or complex regions.
Full Mesh is consequently preferable for precise surface or distal-region analyses, whereas Proxy can provide runtime headroom when broader anatomical correspondence is sufficient. The observed trade-off is specific to the evaluated Proxy configuration.
Alternative proxy generation could preserve more detail in analytically important regions.
Hence, future work could revise the current implementation with less reduction on the hands.

\paragraph{Controlled Gaze Perturbation.}
Uncertainty rays can preserve relevant surface evidence when the center ray misses the intended region, but the resulting footprint often spans multiple anatomical regions. 
They should therefore be interpreted as representing spatial uncertainty rather than as estimating a more precise point of regard. 
The presence of both correct and incorrect region intersections further shows that uncertainty sampling does not by itself determine how ambiguous evidence should be assigned. 
This remains dependent on the chosen weighting and selection strategy. 
Since additional uncertainty rays also increase processing cost, their use introduces a trade-off between robustness to gaze uncertainty and runtime performance.

\paragraph{Surface Pursuit.}
An animation-stable surface provides a temporal reference frame in which target and head motion can be distinguished from gaze motion. 
The classifier could therefore maintain fixation when gaze remained anchored to a moving surface despite changes in world-space direction. 
This validates the intended computational behavior, not surface-pursuit fixation as a general model of human gaze. 
Captured human gaze can introduce noise, latency, and eye--head dynamics that require empirical validation.

\paragraph{Processing Cost with Mirror-Reflected Viewing.}
Mirror-target samples required more whole-sample processing time than matched direct-target samples for Full Mesh and Proxy, whereas Recording was nearly unaffected.
Direct and reflected observations must retain distinct viewing provenance because they can correspond to different gaze targets.
For example, a body part located between the observer and the mirror may be observed directly and must therefore be distinguished from a reflected gaze target.
Nevertheless, whole-sample processing remained below the 90~Hz update interval for both target conditions on the evaluated hardware, indicating that the pipeline can support direct and mirror-reflected processing under the tested conditions, with Proxy providing additional processing headroom.
The timing difference reflects the mirror-target processing path in the evaluated implementation rather than the ray-reflection operation alone, since the explicitly profiled stages account for only part of the difference.

\paragraph{Scaling with Virtual Human Count.}
Processing cost depended on both the number of virtual humans and their spatial arrangement.
Broad-phase rejection can reduce computation when many virtual humans can be excluded early, whereas crowded scenes may require detailed processing of several virtual humans.
On the evaluated hardware, both the mean and run-level p95 processing times remained below the \unithertz{90} update interval even with eight virtual humans.
This indicates that the gaze-analysis stage can operate within a real-time budget under the tested conditions, but does not guarantee real-time performance for a complete XR application, where rendering, interaction, and other processing must share the same frame budget.
For more demanding scenes, recording gaze and performing the analysis offline may therefore be preferable.
The appropriate processing strategy consequently depends on the requirements of the application and the complexity and arrangement of the scene.

\paragraph{Online vs. Offline Reconstruction.}
Our recordings preserve the inputs required to rerun surface mapping, fixation classification, and surface accumulation with revised settings after acquisition, while avoiding their runtime cost when immediate feedback is unnecessary.
Exact agreement between online and reconstructed outputs demonstrates deterministic reproducibility for the evaluated implementation and configuration, but not analytical validity: calibration bias, mapping errors, unsuitable parameters, or implementation errors are also reproduced.
Reproducibility across software versions or hardware platforms additionally requires versioned configurations, dependencies, and assets, together with appropriate compatibility management.

\subsection{Pilot Study}

The pilot complements the deterministic evaluation by demonstrating end-to-end operation with physical HMD eye-tracking input.
Because the instructed anatomical regions do not provide exact point-of-regard ground truth, the results indicate anatomical-region-level feasibility rather than point-level accuracy.
Animation descriptively reduced target hit and target dwell for the upper body and distal limbs, plausibly because target motion changes projected size, velocity, depth, and proximity to other anatomical regions. 
During the waving-hand animation, the hand passes across or near the head, so spatial error, temporal misalignment, or gaze lag can produce center-ray intersections with the head. 
The opposite foot, as the most-attended non-target anatomical region, is instead consistent with the proximity of the two feet. 
These interpretations may help explain the prominent non-target regions, but not the entire reduction in target time. 
Lower target hit also reflects other mappings, missed intersections, invalid measurements, or gaze away from the target, while the difference between target hit and target dwell includes samples not classified as fixation.
Because the pilot combines participant behavior and eye-tracker quality, the fixation subclasses should not be interpreted as direct behavioral evidence of pursuit and require further empirical validation.

\subsection{Application Areas}

The framework supports XR applications in which gaze must be interpreted relative to moving or deforming virtual humans. 
In social VR, animation-stable surface correspondence and anatomical mapping enable analyses from attended virtual humans down to body regions or surface locations \cite{Li2025Avatarmediatedcommunication, Dzardanova2024Exploringimpactnon, Kyrlitsias2020SocialConformityImmersive}, while the multi-virtual-human evaluation characterizes the associated scaling costs. 
The low-overhead Recording configuration enables reconstructable offline gaze analysis in virtual-human studies using HMD eye tracking.
In body-perception and mirror-exposure paradigms, direct and reflected observations can be mapped to the same animation-stable surface while retaining their viewing provenance, supporting comparable surface- and anatomical-region-level analyses \cite{Doellinger2022, MiquelNabau2023, Fiedler2025EvaluatingVRAR, Hartbrich2023}. 
Prospectively, in AR, a tracked but unrendered virtual human could serve as a geometric proxy for the physical body, enabling body-region-level analysis of where participants look at their own body without requiring a rendered avatar, provided tracking, correspondence, and synchronization are sufficiently accurate.

\subsection{Limitations and Future Work}

The deterministic evaluations use simulated gaze and therefore do not capture calibration drift, tracking loss, latency, or coupled eye--head
motion. Bone-derived anatomical labels were also not independently validated. Future work should evaluate measured gaze against external target and anatomical correctness and compare alternative event detectors and mapping methods.
The reported fidelity and processing-cost results are specific to the evaluated geometry, animations, hardware, software, and parameters.
Proxy performance depends on topology and candidate selection, while scaling additionally depends on scene arrangement and the number of virtual humans that require detailed processing. 
Other morphologies, devices, uncertainty models, proxy configurations, and more demanding scene layouts should therefore be evaluated.
The pilot included only five participants using one HMD and cannot separate behavioral, measurement, and synchronization errors. 
A larger validation study should quantify data loss and compare center-ray mappings
across target sizes, viewing distances, and animations. It could also test whether the observed hand--head and foot--foot patterns arise from visual overlap, gaze lag, or anatomical proximity.
Extending the framework to other topology-preserving deformable surfaces, such as garments, soft objects, or non-human characters, would require replacing the human-specific anatomical labels and proxy construction with surface-specific representations. 
Surfaces whose topology changes over time additionally require dynamic correspondence, proxy candidates, and acceleration structures.
\section{Conclusion}

We present \emph{Virtual Human Gaze Analysis}, an open-source framework for fine-grained and reproducible gaze analysis on animated virtual humans in XR. 
At its core is an animation-stable surface representation that preserves gaze locations across changing poses while supporting semantic body-region analysis. 
Building on this representation, the framework integrates uncertainty-aware accumulation, surface-relative fixation analysis, direct and mirror-mediated viewing, and traceable recording with offline reconstruction.
Our evaluation demonstrates the feasibility of combining these capabilities in an interactive XR pipeline and highlights the trade-offs between mapping fidelity, computational cost, and uncertainty handling. 
Deterministic replay reproduced the evaluated online analyses, while the pilot study demonstrated end-to-end operation with physical HMD-integrated eye tracking. 
Together, these results show that the framework provides a practical and reusable foundation for real-time and offline gaze analysis on animated virtual humans, while enabling analyses to be reproduced, revised, and extended after data collection.

\section*{Acknowledgements}
OpenAI GPT-5.6 and Grammarly were used throughout the manuscript for language editing, including grammar correction, rephrasing, and consistency checks. OpenAI GPT-5.6 was additionally used for coding assistance during the development of the reference implementation described in Section 4.

This research has been funded by the Bavarian State Ministry for Digital Affairs in the project XR Hub (A5-3822-2-16).


\bibliographystyle{abbrv-doi}

\bibliography{references}
\end{document}